\documentclass[aps,prl,reprint,superscriptaddress,longbibliography,nofootinbib]{revtex4-2}

\usepackage{amsmath,amssymb,mathtools}
\usepackage{bm}
\usepackage{booktabs}
\usepackage{float}
\usepackage{graphicx}
\usepackage{microtype}
\usepackage{xcolor}
\usepackage[hidelinks]{hyperref}

\hypersetup{
  pdftitle={Multicopy Activation of Device-Independent Key Rates by Local Parity Wiring},
  pdfauthor={Yunguang Han, Xingyuan Bu, Xin Kuang, Yi-Zheng Zhen, Youwen Zhu}
}

\newcommand{\bits}{\{0,1\}}

\newcommand{\hbin}{h_2}
\newcommand{\Fent}{F}
\newcommand{\rDW}{r_{\rm DW}}
\newcommand{\ketbra}[1]{|#1\rangle\!\langle#1|}

\begin{document}

\title{Multicopy Activation of Device-Independent Key Rates by Local Parity Wiring}

\author{Yunguang Han}
\affiliation{College of Computer Science and Technology, Nanjing University of Aeronautics and Astronautics, Nanjing 211106, P.~R.~China}

\author{Xingyuan Bu}
\affiliation{College of Computer Science and Technology, Nanjing University of Aeronautics and Astronautics, Nanjing 211106, P.~R.~China}

\author{Xin Kuang}
\affiliation{College of Computer Science and Technology, Nanjing University of Aeronautics and Astronautics, Nanjing 211106, P.~R.~China}

\author{Yi-Zheng Zhen}
\email{yizheng@ustc.edu.cn}
\thanks{Corresponding author.}
\affiliation{Hefei National Research Center for Physical Sciences at the Microscale and School of Physical Sciences, University of Science and Technology of China, Hefei 230026, P.~R.~China}
\affiliation{Shanghai Research Center for Quantum Science and CAS Center for Excellence in Quantum Information and Quantum Physics, University of Science and Technology of China, Shanghai 201315, P.~R.~China}

\author{Youwen Zhu}
\email{zhuyw@nuaa.edu.cn}
\thanks{Corresponding author.}
\affiliation{College of Computer Science and Technology, Nanjing University of Aeronautics and Astronautics, Nanjing 211106, P.~R.~China}

\begin{abstract}
Device-independent quantum key distribution certifies secrecy from observed
nonlocal correlations, but the attainable rate can change qualitatively depending on how
repeated uses are processed.  Here we establish a certified zero-to-positive
separation between direct and multicopy use of the same fully specified
elementary behavior.  For every fixed block size \(k\ge2\), we construct a
bipartite behavior whose asymptotic one-way direct-reconciliation rate
without private preprocessing is zero.  This zero-rate statement is certified
by an explicit compatible realization.  Local parity wiring of \(k\)
independent copies instead certifies a positive device-independent rate per
consumed copy. The activation results from the different nonlinear effects of parity on
the Bell-test and key-basis statistics.  After the leading one-copy privacy
and reconciliation contributions are balanced, wiring reduces the
reconciliation cost more strongly per copy.  This reverses the sign of the
Devetak--Winter quantity.  Two copies already suffice throughout a nonzero
parameter region certified by interval arithmetic.  The same mechanism
extends to GHZ/Parity--CHSH conference-key agreement, where all bipartite
marginals remain Bell local before and after wiring.  These results show that
local multicopy processing can qualitatively change the certifiable
cryptographic value of an elementary behavior.
\end{abstract}

\maketitle

Device-independent cryptography derives security directly from observed
input--output statistics, without requiring a model of the internal
operation of the devices
~\cite{Bell1964,Clauser1969,Ekert1991,MayersYao1998,Barrett2005,Acin2006,
Brunner2014}. In device-independent quantum key distribution (DIQKD), the
observed Bell violation bounds an adversary's information, while correlations
in the key basis determine the cost of reconciliation. The resulting
asymptotic one-way key rate is lower bounded by the Devetak--Winter expression
~\cite{Devetak2005,Acin2007,Pironio2009}. Advances in entropy bounds,
complete-statistics methods, finite-data analysis, and loophole-free
experiments have brought this principle from foundational proposals toward
concrete implementations
~\cite{Masanes2011,Vazirani2014,ArnonFriedman2018,Masini2022,Sekatski2021,
Woodhead2021,Tan2021,Schwonnek2021,Brown2024,DupuisFawzi2019,Dupuis2020,
Zhang2022,Nadlinger2022,Liu2022,Lu2026}. At the same time, cryptographic
value is not fixed by Bell nonlocality alone
~\cite{Farkas2021,Kaur2020,ArnonLeditzky2021,Christandl2021,Horodecki2022,
HorodeckiErratum2023,Philip2023}: correlations arbitrarily close to the local
set can support near-perfect or even unbounded device-independent key rates
~\cite{Wooltorton2024,Farkas2024}. Local wirings provide a natural way to
process repeated uses through their classical interfaces and can transform or
distill nonlocal correlations
~\cite{Forster2009,BrunnerSkrzypczyk2009,Allcock2009,Tuziemski2015,
Eftaxias2023,Naik2023,Bavaresco2025}. Ulu, Brunner, and Weilenmann recently
used such operations to activate computable DI key-rate lower bounds and
showed separately that a fixed compatible attack can be weakened
~\cite{Ulu2025}. Their activation region, however, did not establish that the
same elementary behavior has zero one-copy rate. This leaves open whether
local wiring can produce a positive device-independent rate from a behavior
whose one-copy rate is rigorously zero for the same protocol.

Here we establish such a zero-to-positive separation for asymptotic one-way
direct reconciliation without private preprocessing. We construct a complete
bipartite behavior for which an explicit compatible realization upper-bounds
the one-copy Devetak--Winter quantity below zero. For every fixed block size
\(k\ge2\), local parity wiring of \(k\) independent copies produces an
effective behavior whose Devetak--Winter quantity is instead lower-bounded
above zero for every compatible realization. The latter follows directly
from the Bell value and key-basis error of the wired behavior and therefore
provides a device-independent positive rate per consumed elementary copy.
The separation thus compares the same complete elementary behavior under
direct and multicopy use, rather than two achievable lower bounds.

The construction separates privacy, agreement, and key error into
independently tunable ingredients. After the leading privacy and
reconciliation contributions are balanced, parity produces a logarithmic
saving in the reconciliation cost per consumed copy that reverses the sign of
the Devetak--Winter balance. We prove the effect analytically for every fixed
\(k\ge2\), show that two copies already suffice throughout a finite parameter
region certified by interval arithmetic, and extend the same mechanism to
device-independent conference-key agreement using GHZ/Parity--CHSH
correlations. In the tripartite construction, every bipartite marginal
remains Bell local before and after wiring, so the conference-key activation
cannot be attributed to a Bell-nonlocal two-party marginal. These results
show that multicopy local processing can qualitatively change the certifiable
cryptographic value of a complete quantum behavior.

\emph{Protocol and rate bounds.---}
We consider asymptotic DIQKD with one-way direct reconciliation from Alice
to Bob, with Alice's measured bit used directly as the raw key and without
private preprocessing.  In each elementary round, Alice chooses
\(x\in\bits\), Bob chooses \(y\in\{0,1,2\}\), and they record binary outputs
\(a,b\), thereby estimating the complete behavior \(P(ab|xy)\).
The settings \(x,y\in\bits\) are used for the CHSH test, while
\((x,y)=(0,2)\) generates the raw key.

Direct and multicopy uses differ in the local processing applied before
reconciliation and privacy amplification.  In direct use, each elementary
round is processed separately.  In a \(k\)-copy block, the same inputs
\(x,y\) are supplied to \(k\) independent copies and the parties return
the parities
\[
 a=\bigoplus_{j=1}^{k}a_j,
 \qquad
 b=\bigoplus_{j=1}^{k}b_j ,
\]
thereby defining the effective behavior \(W_k(P^{\otimes k})\).
The wiring requires neither communication nor postselection.

\begin{figure}[t]
 \centering
 \includegraphics[width=0.95\columnwidth,trim=175 0 120 0,clip]{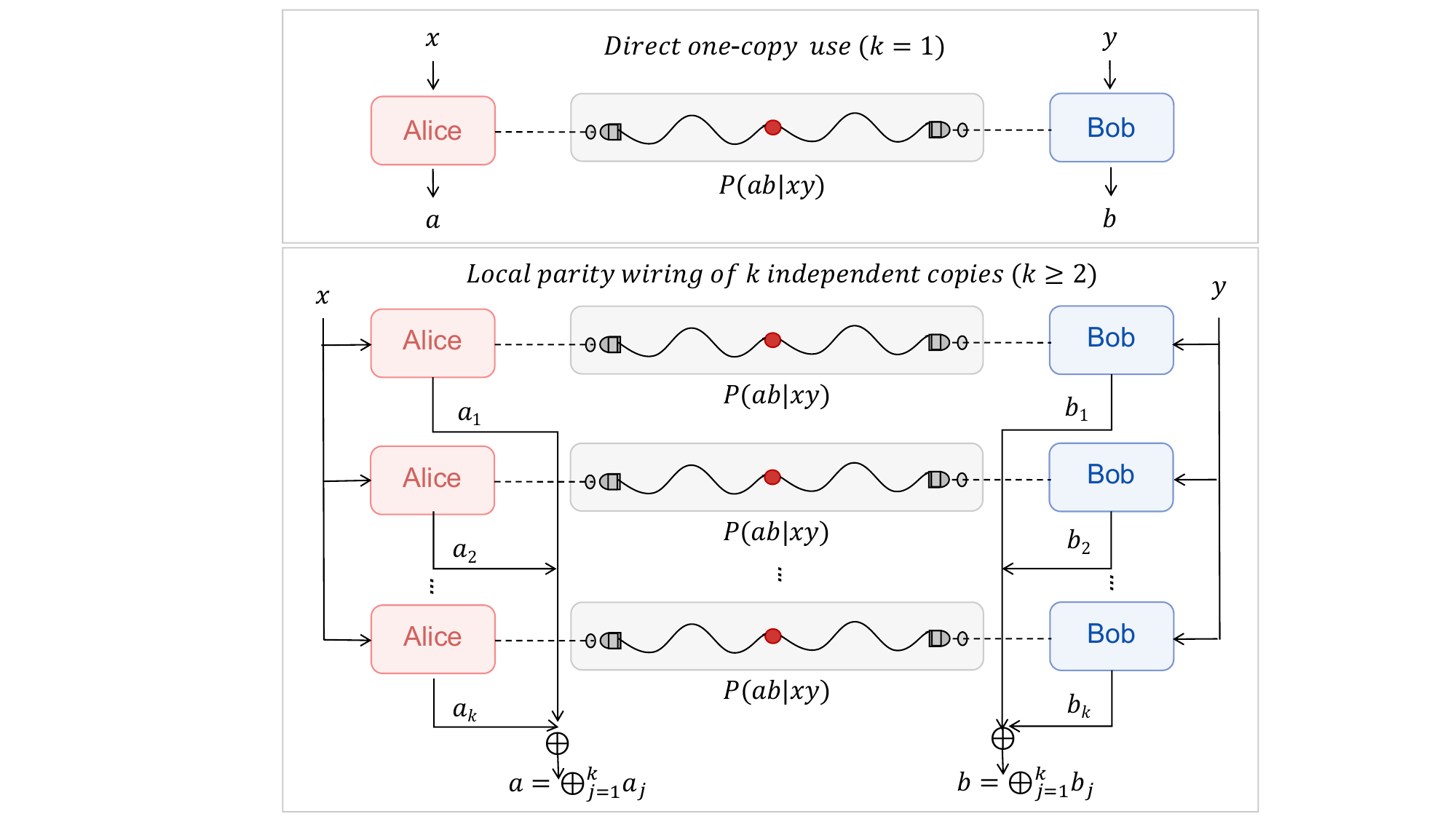}
 \caption{Direct and multicopy uses of the same complete elementary behavior.
 In direct use (top), one input pair produces one output pair.  Under local
 parity wiring (bottom), the same inputs are supplied to \(k\) independent
 copies and each party returns the parity of its local outputs, defining the
 effective behavior \(W_k(P^{\otimes k})\).  The wiring requires neither
 communication nor postselection.}
 \label{fig:result}
\end{figure}

For \(x,y\in\bits\), define the observed correlators
\begin{equation}
 E_{xy}(P):=\sum_{a,b\in\bits}(-1)^{a+b}P(ab|xy),
 \label{eq:correlator}
\end{equation}
and the normalized CHSH value
\begin{equation}
 \gamma(P)=
 \frac{E_{10}(P)-E_{11}(P)}{2}
 +\frac{E_{00}(P)+E_{01}(P)}{2}.
 \label{eq:chsh}
\end{equation}
Its local and quantum bounds are \(1\) and \(\sqrt2\), respectively.
For a complete behavior \(P\), let \(H(A_0|E)_P\) denote the infimum of
Alice's conditional von Neumann entropy over all quantum realizations
compatible with \(P\), with Eve holding the purifying system.  The CHSH
entropy bound gives
\begin{equation}
 \begin{aligned}
 H(A_0|E)_P
 &\ge \Fent[\gamma(P)],\\
 \Fent(\gamma)
 &=1-\hbin\!\left(
   \frac{1+\sqrt{\gamma^2-1}}{2}
   \right).
 \end{aligned}
 \label{eq:chsh-entropy}
\end{equation}
Here the second line applies for \(\gamma\ge1\), and we set
\(\Fent(\gamma)=0\) for \(\gamma\le1\)
~\cite{Acin2007,Pironio2009}.

The signed Devetak--Winter quantity for the direct-reconciliation protocol
considered here is
\begin{equation}
 \rDW(P):=H(A_0|E)_P-H(A_0|B_2)_P .
 \label{eq:rate}
\end{equation}
Here \(H(A_0|B_2)_P\) is the classical conditional entropy fixed entirely
by the observed key-basis distribution \(P(ab|0,2)\), whereas
\(H(A_0|E)_P\) is minimized over all quantum realizations compatible with
the complete behavior \(P\).  This distinction gives the two directions
used below.  A single compatible realization whose Devetak--Winter
quantity is negative suffices to show that \(\rDW(P)<0\), in which case
the nonnegative key rate of the protocol considered here is zero
~\cite{Lukanowski2023}.  Conversely, a positive rate requires a lower
bound on \(H(A_0|E)\) that holds for every compatible realization.

\emph{A complete behavior with zero direct rate.---}
We construct a three-parameter family \(P_{s,\beta,w}\) in which the
privacy contribution and the key-basis error can be tuned separately.
The parameter \(\beta\) sets the Bell strength of a rank-two
Bell-diagonal branch, \(s\) sets its weight, and an Eve-held flag of
strength \(w\) changes only Bob's key output.  The complementary branch
outputs a common bit known to Eve, providing perfect agreement but no
secrecy.  All branches occupy orthogonal subspaces labeled to Eve, so
their direct sum gives an explicit realization of the complete behavior
\(P_{s,\beta,w}(ab|xy)\), rather than merely reproducing its Bell value
and key error.  The full state and measurements are given in
Appendix~\ref{app:bipartite}.

The Bell-diagonal branch is
\begin{equation}
 \begin{aligned}
 \tau(\nu)&=\nu\ketbra{\Phi_+}+(1-\nu)\ketbra{\Phi_-},\\
 \beta&=\sqrt{1+(2\nu-1)^2},
 \end{aligned}
 \label{eq:privacy-branch}
\end{equation}
where \(\nu\in[1/2,1]\) and
\(|\Phi_\pm\rangle=(|00\rangle\pm|11\rangle)/\sqrt2\).
For the measurements specified in Appendix~\ref{app:bipartite}, its
normalized CHSH value is \(\beta\), and its purification saturates the
entropy bound,
\[
 H(A_0|E)=\Fent(\beta).
\]
The Eve-held flag flips only Bob's key output with probability \(w/2\)
and therefore changes the key error without affecting the CHSH
statistics.

The common-bit branch has CHSH value \(1\) and zero key error.  Mixing
the two branches therefore gives
\(\gamma_1=1+s(\beta-1)\) and \(Q_1=sw/2\).
Because Eve knows the orthogonal branch labels, the displayed realization
has \(H(A_0|E)=s\Fent(\beta)\).  The key-basis distribution is a binary
symmetric channel with error \(Q_1\), so that
\(H(A_0|B_2)=\hbin(sw/2)\).  Hence
\begin{equation}
 \rDW(P_{s,\beta,w})\le
 U_1(s,\beta,w):=s\Fent(\beta)-\hbin(sw/2).
 \label{eq:upper}
\end{equation}
Whenever \(U_1<0\), we have \(\rDW(P_{s,\beta,w})<0\), and the direct
one-copy key rate considered here is therefore zero.  Since the displayed
realization reproduces the complete behavior, Eq.~\eqref{eq:upper} is a
complete-behavior upper bound for the same \(P_{s,\beta,w}\) that will
subsequently be wired.

\emph{Activation by local parity wiring.---}
We now apply the local parity wiring defined above to \(k\) independent
copies of \(P_{s,\beta,w}\), producing the effective behavior
\(W_k(P_{s,\beta,w}^{\otimes k})\).  Parity raises each test correlator to
its \(k\)th power, while independent key errors combine through odd-parity
convolution.  With \(\ell=1-s\),
\(t=(\beta^2-1)/\beta\), and \(z=1/\beta\), the relevant one-copy
correlators are \(\ell\pm st\) and \(\ell+sz\).  The resulting Bell value
and key error are
\begin{align}
 \gamma_k&=\frac{(\ell+st)^k-(\ell-st)^k}{2}+(\ell+sz)^k,
 \nonumber\\
 Q_k&=\frac{1-(1-sw)^k}{2}.
 \label{eq:wired-statistics}
\end{align}
Importantly, parity acts on the individual correlators, so
\(\gamma_k\neq\gamma_1^k\) in general.  The expression for \(Q_k\) is the
odd-parity probability of the independent elementary key errors; both
relations are derived in Appendix~\ref{app:wiring}.

Applying the CHSH entropy bound to the effective behavior gives the
device-independent lower bound per consumed elementary copy
\begin{equation}
 \frac1k\rDW\!\left(W_k(P_{s,\beta,w}^{\otimes k})\right)
 \ge L_k(s,\beta,w):=
 \frac{\Fent(\gamma_k)-\hbin(Q_k)}{k}.
 \label{eq:lower}
\end{equation}
The product assumption within each wired block is used only to obtain
\(\gamma_k\) and \(Q_k\).  Once these observed quantities are fixed,
Eq.~\eqref{eq:lower} holds for every quantum realization compatible with
the effective behavior.  The factor \(1/k\) expresses the rate per
consumed elementary copy.

\emph{Theorem.---}
For every integer \(k\ge2\), there exists a complete bipartite behavior
\(P_k\) such that
\begin{equation}
 \rDW(P_k)<0<
 \frac1k\rDW\!\left(W_k(P_k^{\otimes k})\right).
 \label{eq:theorem}
\end{equation}
Thus the same complete elementary behavior has zero direct rate but a
positive device-independent rate after local parity wiring.  In
particular, Eq.~\eqref{eq:theorem} is a zero-to-positive separation rather
than a comparison between two achievable lower bounds.

The activation originates from the different nonlinear actions of parity
on the Bell-test correlators and the key error.  To see the mechanism, let
\(x=sw/2\) be the elementary key-error probability.  For fixed \(k\), the
odd-parity reconciliation cost obeys
\begin{equation}
 \frac1k\hbin\!\left(\frac{1-(1-2x)^k}{2}\right)
 =\hbin(x)-x\log_2k+O_k(x^2|\log x|).
 \label{eq:mechanism}
\end{equation}
Thus parity produces an additive \(x\log_2k\) saving in the reconciliation
cost per consumed copy.  The three parameters provide independent controls:
the Bell strength \(\beta\) sets the privacy of the Bell-diagonal branch,
its weight \(s\) sets the branch contribution to the complete behavior, and
the key-only flag \(w\) tunes reconciliation without changing the Bell-test
statistics.  These independent controls allow the leading one-copy privacy
and reconciliation contributions to be balanced, so that the normally
subleading parity-induced saving can determine the sign.

Near the local threshold, the privacy curve has the expansion
\begin{equation}
 \Fent(1+\epsilon)=\frac{\epsilon}{\ln2}
 +\frac{5\epsilon^2}{6\ln2}+O(\epsilon^3).
 \label{eq:privacy-expansion}
\end{equation}
The parameters can then be chosen so that the remaining corrections make
the one-copy quantity negative, while the parity-induced reconciliation
saving makes the wired quantity positive for every fixed \(k\ge2\).
All other corrections are asymptotically smaller.
Appendix~\ref{app:proof} gives an explicit admissible parameter family and
controls the remainders.

The asymptotic construction proves existence and isolates the mechanism,
but approaches the local boundary.  We next show that the same sign
separation persists throughout a nonzero three-dimensional parameter
region.

\emph{A finite two-copy witness.---}
The analytic construction approaches the local boundary in order to make the
sign change transparent, but the effect is not confined to that limit.
Already for two copies, the same three-parameter family contains a
representative finite witness with
\[
 U_1\simeq-3.88\times10^{-6},\qquad
 L_2\simeq+3.88\times10^{-6}\ \text{bits per copy}.
\]
Moreover, outward-rounded interval arithmetic certifies
\(U_1<0<L_2\) throughout a nonzero three-dimensional region of the family
\(P_{s,\beta,w}\).  Appendix~\ref{app:finite} gives the witness parameters
and the interval enclosure.

\begin{figure*}[t]
 \centering
 \includegraphics[width=\textwidth]{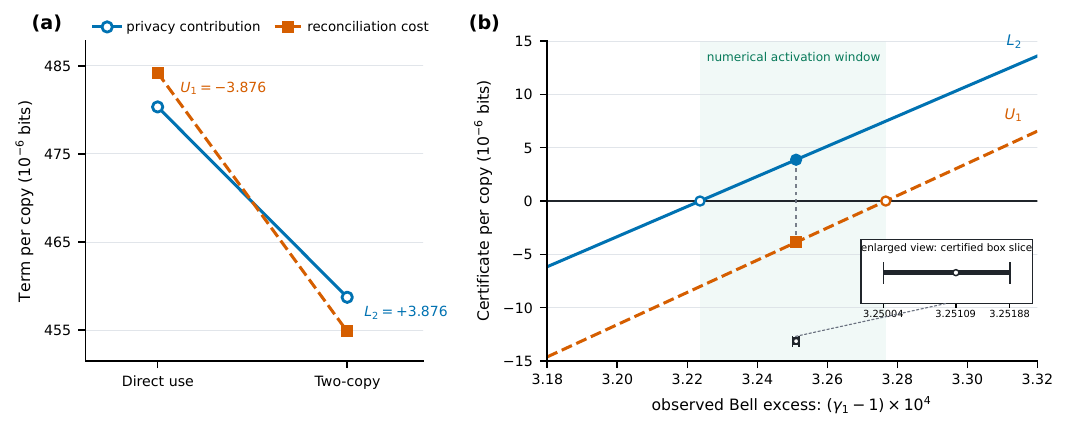}
\caption{Finite two-copy activation and its information-theoretic origin.
\textbf{(a)} Privacy contributions (solid line, circles)—the
compatible-realization value for direct use and the device-independent
entropy lower bound after wiring—and reconciliation costs (dashed line,
squares), all normalized per elementary copy.  The reconciliation term
decreases by more than the privacy term, changing the signed gap from
\(U_1<0\) to \(L_2>0\).
\textbf{(b)} At fixed \((s_\star,w_\star)\), the solid and dashed curves show
\(L_2\) and \(U_1\), respectively.  Their zero crossings (circles) delimit
the activation window, while the filled markers locate the witness.  The
inset enlarges the \(\beta\) slice of the three-dimensional parameter region
certified by interval arithmetic; its horizontal scale is magnified relative
to the main panel.}
 \label{fig:finite-reversal}
\end{figure*}

Figure~\ref{fig:finite-reversal} summarizes this finite realization.
Panel~(a) compares the privacy and reconciliation contributions per
elementary copy for direct use and two-copy wiring, showing that the
reconciliation term decreases by the larger amount and flips the signed
gap from \(U_1<0\) to \(L_2>0\).  Panel~(b) shows that the witness lies
inside the activation window along the fixed \((s_\star,w_\star)\) slice,
while the inset enlarges the corresponding slice of the rigorously
certified three-dimensional region.

\emph{Conference-key activation with Bell-local bipartite marginals.---}

Conference key agreement and its device-independent variants have been studied in theoretical, finite-key, and experimental settings ~\cite{Epping2017,Grasselli2018,Proietti2021,Murta2020,
Ribeiro2018,Grasselli2021,Grasselli2023,Ishihara2025}. Recent work has further clarified the resource requirements of standard device-independent conference key agreement, showing that genuine multipartite entanglement is not necessary ~\cite{Wooltorton2025}. To test whether the activation mechanism relies on a Bell-nonlocal pairwise link, we extend the construction to three-party device-independent conference key agreement, where Alice's raw key must be recovered by both
Bob and Charlie.  

For a complete tripartite behavior \(P(abc|xyz)\), with \(A_0\), \(B_2\),
and \(C_2\) defining the key-generating settings, we use the signed
direct-reconciliation quantity
\begin{equation}
 \rDW^{\rm conf}(P):=H(A_0|E)_P-
 \max\!\left\{H(A_0|B_2)_P,H(A_0|C_2)_P\right\}.
 \label{eq:conference-rate}
\end{equation}
The maximum appears because the public reconciliation information must
allow both Bob and Charlie to recover Alice's raw key.  As before,
\(H(A_0|E)_P\) is minimized over all quantum realizations compatible with
the complete behavior, while the two reconciliation terms are fixed by its
key-generating statistics.  The same upper- and lower-bound logic therefore
applies, with the reconciliation cost determined by the worse recipient.

We realize the same mechanism tripartitely by replacing the Bell-diagonal
privacy branch with a GHZ-diagonal branch
~\cite{Greenberger1990,Mermin1990} and CHSH with the Parity--CHSH test
~\cite{Ribeiro2018,Grasselli2021}.  For the normalization used here,
Parity--CHSH gives the same entropy lower bound as
Eq.~\eqref{eq:chsh-entropy}.  Two Eve-held flags tune the key errors of Bob
and Charlie without changing the test, and their joint error distribution
is chosen to be closed under partywise parity.  With symmetric flags, both
recipients have crossover probability \(Q_k\), so the one-copy upper bound
\(U_1\) and the wired lower bound \(L_k\) carry over without modification.
Consequently, for every fixed \(k\ge2\), the analogue of
Eq.~\eqref{eq:theorem} holds with \(\rDW\) replaced by
\(\rDW^{\rm conf}\).  Bob and Charlie decode the same wired parity of
Alice's raw key, with the reconciliation cost set by the worse of the two
recipient channels.  Appendix~\ref{app:tripartite} gives the explicit
state, measurements, and error convolution.

In this construction, every bipartite marginal remains Bell local before
and after wiring.  Tracing out any party removes the GHZ coherence and
leaves a separable correlated state; the error flags act only through local
relabelings, and the common-bit branch is local.  Hence every bipartite
marginal of the elementary behavior is Bell local.  Marginalizing after
partywise parity gives the corresponding local wiring of that bipartite
marginal, and local behaviors remain local under such wirings.  The result
therefore holds for every finite parity block
(Appendix~\ref{app:pairwise}).  Thus the conference-key activation cannot
be reduced to the activation of a Bell-nonlocal two-party marginal.

\emph{Conclusion.---}
We have established a certified zero-to-positive separation between direct
and multicopy use of the same complete behavior.  For every fixed
\(k\ge2\), there exists a bipartite behavior whose asymptotic one-way
direct-reconciliation rate without private preprocessing is zero, whereas
local parity wiring of \(k\) independent copies yields a positive
device-independent rate per consumed copy.  The zero-rate statement follows
from an explicit realization compatible with the complete behavior, while
the positive wired rate is certified independently of its underlying
realization.  Two copies already suffice at finite parameters, and the
separation persists throughout a nonzero parameter region.  Thus the result
establishes a change in the certifiable cryptographic value of the same
elementary behavior, rather than a comparison between two achievable lower
bounds.

The activation originates from the different nonlinear effects of parity
processing on secrecy and reconciliation.  The construction balances these
two contributions at the single-copy level, while multicopy wiring reduces
the reconciliation cost more strongly and reverses their ordering.  The
advantage therefore reflects a change in the full
privacy--reconciliation tradeoff rather than Bell violation alone.  The
same mechanism applies for every fixed block size and extends to device-independent conference key agreement.  In the tripartite
construction, every bipartite marginal remains Bell local before and after
wiring, showing that the conference-key activation cannot be reduced to an
activated Bell-nonlocal pairwise link.

More broadly, the result suggests a route to designing multicopy
device-independent protocols by optimizing how local processing reshapes
the test and key-generation statistics jointly, rather than by targeting
Bell violation alone.  Parity wiring provides a simple instance of
this principle; other local wirings, Bell tests, and entropy bounds may
lead to larger or more robust activation regions and to analogous effects
in multipartite and network cryptographic settings.  Our present analysis
assumes asymptotic direct reconciliation, no private preprocessing, and
independent copies within each wired block.  Extending the framework to
optimized preprocessing, devices with memory, finite statistics, and
realistic loss would clarify how far the effect persists beyond the present
construction.  Whether such a separation survives optimized single-copy
preprocessing is an important next step for establishing a stronger form
of multicopy device-independent key activation.

\section*{Acknowledgments}
This work was supported by the National Natural Science Foundation of China
(Grant Nos.~ 62671305, 62201252 and 12475028), the Anhui Provincial Natural Science
Foundation (Grant No.~2308085MA26), and the Fundamental Research Funds for
the Central Universities (Grant Nos.~NS2025030, NL2026011, and WK9990000125).

\section*{Data Availability}

The code used to reproduce the numerical results is available in
Ref.~\cite{ActivationCode2026}.

\bibliography{references}

\clearpage
\onecolumngrid
\appendix
\setcounter{secnumdepth}{1}

\section{Explicit compatible realization and one-copy upper bound}
\label{app:bipartite}

For the one-copy upper bound used in the main text, the compatible
realization must reproduce the complete behavior
\(P_{s,\beta,w}(ab|xy)\), rather than only its CHSH value and key error.
We now give such a realization explicitly.  It combines three ingredients:
a Bell-diagonal branch that saturates the CHSH entropy bound, a classical
flag that changes only the key-basis error, and an Eve-known common-bit
branch that provides agreement without secrecy.  The corresponding sectors
are mutually orthogonal, and their labels are available to Eve, allowing
the conditional entropy to be evaluated exactly.

The Bell-diagonal branch is
\begin{equation}
 \tau(\nu)=\nu\ketbra{\Phi_+}+(1-\nu)\ketbra{\Phi_-},
 \qquad
 |\Phi_\pm\rangle=\frac{|00\rangle\pm|11\rangle}{\sqrt2},
 \label{eq:app-bell-state}
\end{equation}
with \(r=2\nu-1\in[0,1]\).  On this branch Alice measures
\begin{equation}
 A_0=Z,\qquad A_1=X,
 \label{eq:app-alice}
\end{equation}
while Bob's test observables are
\begin{equation}
 \begin{aligned}
 B_0&=Z\cos\theta+X\sin\theta,\\
 B_1&=Z\cos\theta-X\sin\theta,
 \qquad \tan\theta=r .
 \end{aligned}
 \label{eq:app-bob-test}
\end{equation}
For \(B_2=Z\), the key outcomes agree.  Defining
\begin{equation}
 \beta=\sqrt{1+r^2},\qquad
 t=\frac{\beta^2-1}{\beta},\qquad
 z=\frac1\beta,
 \label{eq:app-tz}
\end{equation}
gives
\begin{equation}
 \langle A_1B_0\rangle=t,\quad
 \langle A_1B_1\rangle=-t,\quad
 \langle A_0B_0\rangle=\langle A_0B_1\rangle=z,
 \label{eq:app-correlators}
\end{equation}
and hence the normalized CHSH value \(t+z=\beta\).

This branch also saturates the CHSH entropy bound.  For the purification
\[
 |\psi\rangle_{ABE}
 =\sqrt{\nu}\,|\Phi_+\rangle|+\rangle_E
 +\sqrt{1-\nu}\,|\Phi_-\rangle|-\rangle_E ,
\]
where the two Eve states are orthogonal, Alice's \(Z\) measurement produces
equiprobable conditional pure states of Eve with overlap \(r\).  Therefore
\begin{equation}
 H(A_0|E)
 =1-\hbin(\nu)
 =1-\hbin\!\left(
   \frac{1+\sqrt{\beta^2-1}}{2}
   \right)
 =\Fent(\beta).
 \label{eq:app-saturation}
\end{equation}

To tune the key error independently of the test statistics, introduce a
classical flag \(U\in\bits\), available to Eve, with
\[
 p_0=1-w/2,\qquad p_1=w/2 .
\]
On sector \(u\), Bob uses \(B_2^{(u)}=(-1)^uZ\), so that \(u=1\)
flips only his key output while leaving \(B_0\) and \(B_1\) unchanged.
Let
\[
 V_u|ab\rangle=|a,2u+b\rangle
\]
embed the two-qubit Bell-diagonal state into orthogonal Bob sectors.
An explicit state on
\(\mathbb C^4\otimes\mathbb C^6\) is
\begin{equation}
 \rho_{AB}
 =s\sum_{u=0}^1p_uV_u\tau(\nu)V_u^\dagger
 +(1-s)\rho_{\rm com},
 \label{eq:app-bip-state}
\end{equation}
where
\begin{equation}
 \rho_{\rm com}
 =\frac12\sum_{\lambda=0}^1
 |2+\lambda,4+\lambda\rangle
 \langle2+\lambda,4+\lambda|.
 \label{eq:app-bip-common}
\end{equation}
The common-bit sector outputs the same uniformly random bit \(\lambda\)
for every input, and this bit is known to Eve.

For completeness, the measurements on the full Hilbert spaces can be
chosen explicitly block diagonal.  With the decompositions
\[
 \mathbb C^4=\mathbb C^2_{\rm q}\oplus\mathbb C^2_{\rm c},
 \qquad
 \mathbb C^6=\mathbb C^2_{0}\oplus
              \mathbb C^2_{1}\oplus
              \mathbb C^2_{\rm c},
\]
take
\begin{equation}
 \begin{aligned}
 \widetilde A_0&=Z\oplus Z,
 &\widetilde A_1&=X\oplus Z,\\
 \widetilde B_0&=B_0\oplus B_0\oplus Z,\\
 \widetilde B_1&=B_1\oplus B_1\oplus Z,\\
 \widetilde B_2&=Z\oplus(-Z)\oplus Z .
 \end{aligned}
 \label{eq:app-full-observables}
\end{equation}
The spectral projectors of these observables define the binary
measurements for every input.  Hence Eqs.~\eqref{eq:app-bip-state} and
\eqref{eq:app-full-observables} specify the complete behavior
\(P_{s,\beta,w}(ab|xy)\), not only the two scalar statistics used in the
rate bounds.

With \(q_+=\nu\) and \(q_-=1-\nu\), one purification is
\begin{align}
 |\Psi\rangle={}&
 \sum_{\substack{u\in\bits\\ \sigma\in\{+,-\}}}
 \sqrt{s p_uq_\sigma}\,
 V_u|\Phi_\sigma\rangle|{\rm q},u,\sigma\rangle_E
 \nonumber\\
 &+\sum_{\lambda=0}^1\sqrt{\frac{1-s}{2}}\,
 |2+\lambda,4+\lambda\rangle
 |{\rm c},\lambda\rangle_E .
 \label{eq:app-bip-purification}
\end{align}
All Eve labels in Eq.~\eqref{eq:app-bip-purification} are mutually
orthogonal.  The quantum sectors therefore contribute
\(\Fent(\beta)\) to \(H(A_0|E)\), whereas the common-bit sector contributes
zero, giving
\begin{equation}
 H(A_0|E)=s\Fent(\beta).
 \label{eq:app-bip-privacy}
\end{equation}
The only key mismatch occurs in the quantum sector with \(u=1\).
Consequently the complete key-basis distribution is a binary symmetric
channel with crossover probability
\[
 Q_1=s p_1=\frac{sw}{2},
\]
and hence
\begin{equation}
 H(A_0|B_2)=\hbin(sw/2).
 \label{eq:app-bip-reconciliation}
\end{equation}

Since the realization above belongs to the set of quantum realizations
compatible with \(P_{s,\beta,w}\),
\begin{equation}
 \rDW(P_{s,\beta,w})
 \le U_1(s,\beta,w)
 :=s\Fent(\beta)-\hbin(sw/2).
 \label{eq:app-u1}
\end{equation}
Equation~\eqref{eq:app-u1} is therefore a complete-behavior one-copy
upper bound.  Whenever \(U_1<0\), this single compatible realization is
sufficient to imply \(\rDW(P_{s,\beta,w})<0\), and hence zero direct rate
for the protocol considered in the main text.  No optimality of the
displayed realization is required.

\section{Parity-wired behavior and multicopy lower bound}
\label{app:wiring}

We now derive the two observable quantities entering the multicopy lower
bound: the normalized CHSH value and the key-basis crossover probability.
The product assumption within each wired block is used only to obtain these
statistics.  Once they are fixed, the CHSH entropy bound is applied directly
to the effective behavior and is independent of its internal realization.

For \(k\) independent copies, the parties return
\[
 a=\bigoplus_{j=1}^k a_j,\qquad
 b=\bigoplus_{j=1}^k b_j .
\]
In the \(\pm1\) representation,
\[
 (-1)^{a+b}
 =\prod_{j=1}^k(-1)^{a_j+b_j}.
\]
Independence of the copies therefore gives
\[
 E_{xy}^{(k)}
 =\prod_{j=1}^k E_{xy}
 =E_{xy}^k .
\]
Writing \(\ell=1-s\), the elementary correlators of
\(P_{s,\beta,w}\) are
\[
 E_{10}=\ell+st,\qquad
 E_{11}=\ell-st,\qquad
 E_{00}=E_{01}=\ell+sz .
\]
The normalized CHSH value after wiring is consequently
\begin{equation}
 \gamma_k=
 \frac{(\ell+st)^k-(\ell-st)^k}{2}
 +(\ell+sz)^k .
 \label{eq:app-gamma}
\end{equation}
Parity acts on the individual correlators rather than on their CHSH sum,
so in general \(\gamma_k\neq\gamma_1^k\).

For the key basis, let
\[
 e_j:=a_j\oplus b_j
\]
be the elementary error bit.  It is Bernoulli with
\(\Pr(e_j=1)=x=sw/2\), and is independent of Alice's uniform key bit.
The wired error is
\[
 e=\bigoplus_{j=1}^ke_j .
\]
Hence
\[
 1-2Q_k
 =\mathbb E[(-1)^e]
 =\prod_{j=1}^k\mathbb E[(-1)^{e_j}]
 =(1-2x)^k,
\]
which gives
\begin{equation}
 Q_k=\frac{1-(1-2x)^k}{2}
 =\frac{1-(1-sw)^k}{2}.
 \label{eq:app-q}
\end{equation}
Because each elementary key bit is uniform and independent of its error
variable, this property is preserved under parity.  The effective key
channel is therefore binary symmetric, with
\(H(A_0|B_2)=\hbin(Q_k)\).

Applying the CHSH entropy relation to the wired behavior yields
\begin{equation}
 \frac1k\rDW\!\left(W_k(P_{s,\beta,w}^{\otimes k})\right)
 \ge
 L_k(s,\beta,w)
 :=\frac{\Fent(\gamma_k)-\hbin(Q_k)}{k},
 \label{eq:app-lk}
\end{equation}
where \(\Fent(\gamma)=0\) for \(\gamma\le1\), as in the main text.
The factor \(1/k\) converts the Devetak--Winter quantity of one wired block
to bits per consumed elementary copy.  Importantly, the product assumption
is used only in deriving \(\gamma_k\) and \(Q_k\); once these observed
quantities are fixed, Eq.~\eqref{eq:app-lk} holds for every quantum
realization compatible with the effective behavior.
Equations~\eqref{eq:app-gamma}--\eqref{eq:app-lk} establish the multicopy
lower bound used in the separation proof.

\section{Proof of activation for every fixed block size}
\label{app:proof}

Fix an arbitrary integer \(k\ge2\).  We construct an admissible
one-parameter family for which the one-copy upper bound is negative while
the \(k\)-copy lower bound is positive.  The construction approaches the
local threshold and balances the leading privacy and reconciliation
contributions.  Parity then leaves an additional reconciliation saving that
determines the sign, while a superpolynomially small mixing weight suppresses
all other corrections.

Near the local threshold, the entropy curve satisfies
\begin{equation}
 \Fent(1+\epsilon)
 =\frac{\epsilon}{\ln2}
 +\frac{5\epsilon^2}{6\ln2}
 +O(\epsilon^3).
 \label{eq:app-f-expansion}
\end{equation}
Indeed,
\[
 1-\hbin\!\left(\frac{1+r}{2}\right)
 =\frac1{\ln2}
 \left(\frac{r^2}{2}+\frac{r^4}{12}+O(r^6)\right),
\]
and \(r^2=(1+\epsilon)^2-1\).

Choose constants \(c,d>0\) such that
\begin{equation}
 cd>\frac53,\qquad d<\ln k.
 \label{eq:app-cd}
\end{equation}
For \(\epsilon>0\), define
\begin{equation}
 \beta_\epsilon=1+\epsilon,\qquad
 w_\epsilon=c\epsilon^2,\qquad
 s_\epsilon=
 \frac{2}{c\epsilon^2}
 \exp\!\left(1-d-\frac{2}{c\epsilon}\right).
 \label{eq:app-family}
\end{equation}
As \(\epsilon\to0^+\), the mixing weight satisfies
\(s_\epsilon=o(\epsilon^m)\) for every \(m>0\).  Hence
\(\beta_\epsilon\), \(w_\epsilon\), and \(s_\epsilon\) lie in their
admissible domains for all sufficiently small \(\epsilon\).
We write
\[
 U_{1,\epsilon}
 :=U_1(s_\epsilon,\beta_\epsilon,w_\epsilon),
 \qquad
 L_{k,\epsilon}
 :=L_k(s_\epsilon,\beta_\epsilon,w_\epsilon).
\]

Let
\[
 x_\epsilon:=\frac{s_\epsilon w_\epsilon}{2}.
\]
Equation~\eqref{eq:app-family} gives
\begin{equation}
 x_\epsilon=
 \exp\!\left(1-d-\frac{2}{c\epsilon}\right),
 \qquad
 \ln x_\epsilon=1-d-\frac{2}{c\epsilon}.
 \label{eq:app-logx}
\end{equation}
For small \(x\),
\begin{equation}
 \hbin(x)
 =\frac{x(-\ln x+1)}{\ln2}+O(x^2).
 \label{eq:app-h-expansion}
\end{equation}
Using \(x_\epsilon=s_\epsilon c\epsilon^2/2\) and
Eq.~\eqref{eq:app-logx}, we obtain
\begin{equation}
 \frac{\hbin(x_\epsilon)}{s_\epsilon}
 =\frac{\epsilon}{\ln2}
 +\frac{cd\,\epsilon^2}{2\ln2}
 +o(\epsilon^2).
 \label{eq:app-h-scaled}
\end{equation}
Combining Eqs.~\eqref{eq:app-f-expansion} and
\eqref{eq:app-h-scaled} gives
\begin{equation}
 \lim_{\epsilon\to0^+}
 \frac{U_{1,\epsilon}}{s_\epsilon\epsilon^2}
 =
 \frac{5/6-cd/2}{\ln2}<0.
 \label{eq:app-u-limit}
\end{equation}
The first condition in Eq.~\eqref{eq:app-cd} therefore implies
\(U_{1,\epsilon}<0\) for all sufficiently small \(\epsilon\).
The compatible realization of Appendix~\ref{app:bipartite} then gives a
zero one-copy direct rate.

We next consider the wired lower bound.  For fixed \(k\),
Eq.~\eqref{eq:app-gamma} is polynomial in \(s\).  At \(s=0\),
\begin{equation}
 \left.
 \frac{\partial\gamma_k}{\partial s}
 \right|_{s=0}
 =k(t+z-1)
 =k(\beta-1).
 \label{eq:app-gamma-derivative}
\end{equation}
For \(\beta\) in a fixed neighborhood of \(1\), the second derivative with
respect to \(s\) is uniformly bounded.  Substituting
\(\beta_\epsilon=1+\epsilon\) therefore yields
\begin{equation}
 \gamma_k
 =1+k s_\epsilon\epsilon+O_k(s_\epsilon^2)>1
 \label{eq:app-gamma-expansion}
\end{equation}
for sufficiently small \(\epsilon\).
Since \(s_\epsilon/\epsilon^2\to0\), the expansion
\(\Fent(1+\delta)=\delta/\ln2+O(\delta^2)\) gives
\begin{equation}
 \frac{\Fent(\gamma_k)}{k}
 =\frac{s_\epsilon\epsilon}{\ln2}
 +o(s_\epsilon\epsilon^2).
 \label{eq:app-security-expansion}
\end{equation}
Thus the wired privacy contribution per consumed copy retains the same
leading term as the one-copy privacy contribution at the scale relevant for
the sign separation.

For the reconciliation term,
Eq.~\eqref{eq:app-q} gives
\begin{equation}
 Q_k=kx_\epsilon+O_k(x_\epsilon^2).
 \label{eq:app-q-expansion}
\end{equation}
Substituting this into Eq.~\eqref{eq:app-h-expansion} yields
\begin{equation}
 \frac{\hbin(Q_k)}{k}
 =\hbin(x_\epsilon)
 -x_\epsilon\log_2 k
 +O_k(x_\epsilon^2|\ln x_\epsilon|).
 \label{eq:app-parity-saving}
\end{equation}
The second term is the parity-induced reconciliation saving.
All remaining corrections are negligible relative to
\(s_\epsilon\epsilon^2\).  For example,
\[
 \frac{x_\epsilon^2|\ln x_\epsilon|}
      {s_\epsilon\epsilon^2}
 =O(s_\epsilon\epsilon)\longrightarrow0 .
\]
Equations~\eqref{eq:app-h-scaled},
\eqref{eq:app-security-expansion}, and
\eqref{eq:app-parity-saving} therefore imply
\begin{equation}
 \lim_{\epsilon\to0^+}
 \frac{L_{k,\epsilon}}{s_\epsilon\epsilon^2}
 =
 \frac{c(\ln k-d)}{2\ln2}>0.
 \label{eq:app-l-limit}
\end{equation}
The second condition in Eq.~\eqref{eq:app-cd} hence gives
\(L_{k,\epsilon}>0\) for all sufficiently small \(\epsilon\).

The two strict limits imply the existence of
\(\epsilon_0(k)>0\) such that
\begin{equation}
 U_{1,\epsilon}<0<L_{k,\epsilon}
 \qquad
 (0<\epsilon<\epsilon_0(k)).
 \label{eq:app-sign-separation}
\end{equation}
For example,
\begin{equation}
 c_k=\frac{10}{3\ln k},
 \qquad
 d_k=\frac34\ln k
 \label{eq:app-balanced-constants}
\end{equation}
satisfy Eq.~\eqref{eq:app-cd}.  With this choice, the limiting coefficients
in Eqs.~\eqref{eq:app-u-limit} and \eqref{eq:app-l-limit} are respectively
\[
 -\frac{5}{12\ln2},
 \qquad
 +\frac{5}{12\ln2}.
\]
This symmetric choice is not required for the proof, but makes the sign
separation explicit.

Since \(k\) was fixed before the parameters \(c_k,d_k\) and
\(\epsilon\) were chosen, the resulting elementary behavior may depend on
\(k\).  Thus the proof establishes the quantifier stated in the main-text
theorem: for every fixed \(k\ge2\), there exists a complete elementary
behavior with zero direct rate and a positive \(k\)-copy wired rate per
consumed copy.

\section{Tripartite conference-key realization and rate bounds}
\label{app:tripartite}

We now extend the bipartite construction to three-party conference key
agreement.  The extension must preserve three features simultaneously:
a tight entropy relation for Alice's key bit, symmetric reconciliation with
Bob and Charlie, and closure of the joint recipient-error distribution under
partywise parity.  A GHZ-diagonal privacy branch together with a symmetric
\(\mathbb Z_2^2\) flag family provides these properties, allowing the same
scalar functions \(U_1\), \(\gamma_k\), \(Q_k\), and \(L_k\) to be used.
We denote the resulting complete tripartite behavior by
\(P^{\rm conf}_{s,\beta,w}(abc|xyz)\).

The privacy branch is
\begin{equation}
 \tau_{\rm G}(\nu)
 =\nu\ketbra{{\rm GHZ}_+}
 +(1-\nu)\ketbra{{\rm GHZ}_-},
 \qquad
 |{\rm GHZ}_\pm\rangle
 =\frac{|000\rangle\pm|111\rangle}{\sqrt2},
 \label{eq:app-ghz}
\end{equation}
with \(r=2\nu-1\in[0,1]\).  On this branch we choose
\begin{align}
 A_0&=Z,\qquad A_1=X,\qquad C_0=C_1=X,
 \nonumber\\
 B_0&=Z\cos\theta+X\sin\theta,\qquad
 B_1=Z\cos\theta-X\sin\theta,
 \qquad \tan\theta=r,
 \label{eq:app-ghz-measurements}\\
 B_2&=C_2=Z.
 \nonumber
\end{align}
The normalized Parity--CHSH expression is
\begin{equation}
 \mathcal B_{\rm pC}
 =
 \left\langle
 A_1\frac{B_0-B_1}{2}C_0
 \right\rangle
 +
 \left\langle
 A_0\frac{B_0+B_1}{2}
 \right\rangle ,
 \label{eq:app-pchsh}
\end{equation}
with local and quantum bounds \(1\) and \(\sqrt2\), respectively.
For the state in Eq.~\eqref{eq:app-ghz}, its value is
\[
 \beta=\sqrt{1+r^2},
\]
and the displayed purification of the GHZ-diagonal state gives
\[
 H(A_0|E)=1-\hbin(\nu)=\Fent(\beta).
\]
Moreover, for the normalization in Eq.~\eqref{eq:app-pchsh}, every
compatible realization with Parity--CHSH value \(\gamma\) obeys
\[
 H(A_0|E)\ge\Fent(\gamma)
\]
~\cite{Ribeiro2018,Grasselli2021}.
Here \(A_0\) is Alice's key observable, \(B_2\) and \(C_2\) are the
recipients' key observables, and \(C_1=X\) completes the specified test
settings but does not enter Eq.~\eqref{eq:app-pchsh}.

To tune the two recipient errors while preserving the test statistics,
Eve stores flags \(U,V\in\bits\) with distribution
\begin{equation}
 \pi_{00}=1-\frac{3w}{4},\qquad
 \pi_{01}=\pi_{10}=\pi_{11}=\frac{w}{4}.
 \label{eq:app-flags}
\end{equation}
On the privacy branch the key variables are therefore
\[
 (A,B,C)=(T,T\oplus U,T\oplus V),
\]
where \(T\) is uniform.  Each Alice--recipient channel has crossover
probability \(w/2\).  The symmetric choice in
Eq.~\eqref{eq:app-flags} also makes the three nontrivial Fourier
coefficients of the joint error distribution equal, which is the closure
property needed under partywise parity.

The complementary branch is an Eve-known common bit.  Alice returns this
bit for \(x=0\) and a fixed output for \(x=1\), while Bob and Charlie
return the common bit for all inputs.  This branch has Parity--CHSH value
\(1\), perfect key agreement, and zero secrecy.  Mixing it with the privacy
branch with weights \(1-s\) and \(s\) gives
\begin{equation}
 \gamma_1=1+s(\beta-1),
 \qquad
 Q_1=\frac{sw}{2}
 \label{eq:app-trip-onecopy}
\end{equation}
for both Alice--recipient key channels.

To specify the complete behavior explicitly, define
\[
 V_{uv}|abc\rangle=|a,2u+b,2v+c\rangle
\]
and
\begin{equation}
 \rho_{\rm L}
 =\frac12\sum_{\lambda=0}^1
 |2+\lambda,4+\lambda,4+\lambda\rangle
 \langle2+\lambda,4+\lambda,4+\lambda|.
 \label{eq:app-trip-local}
\end{equation}
An explicit state on
\(\mathbb C^4\otimes\mathbb C^6\otimes\mathbb C^6\) is
\begin{equation}
 \rho_{ABC}
 =
 s\sum_{u,v\in\bits}
 \pi_{uv}V_{uv}\tau_{\rm G}(\nu)V_{uv}^\dagger
 +(1-s)\rho_{\rm L}.
 \label{eq:app-trip-state}
\end{equation}

With the decompositions
\[
 \mathbb C^4
 =\mathbb C^2_{\rm q}\oplus\mathbb C^2_{\rm c},
\]
and
\[
 \mathbb C^6
 =\mathbb C^2_0\oplus
  \mathbb C^2_1\oplus
  \mathbb C^2_{\rm c},
\]
the full observables may be chosen block diagonal as
\begin{align}
 \widetilde A_0&=Z\oplus Z,
 &
 \widetilde A_1&=X\oplus I,
 \nonumber\\
 \widetilde B_0&=B_0\oplus B_0\oplus Z,
 &
 \widetilde B_1&=B_1\oplus B_1\oplus Z,
 \nonumber\\
 \widetilde B_2&=Z\oplus(-Z)\oplus Z,
 \label{eq:app-trip-full-measurements}\\
 \widetilde C_0&=X\oplus X\oplus Z,
 &
 \widetilde C_1&=X\oplus X\oplus Z,
 \nonumber\\
 \widetilde C_2&=Z\oplus(-Z)\oplus Z.
 \nonumber
\end{align}
Here the identity in the common sector of \(\widetilde A_1\) produces
Alice's fixed output for \(x=1\).  The spectral projectors of these
observables define the binary measurements for every input.

Let \(q_+=\nu\) and \(q_-=1-\nu\).  A purification of
Eq.~\eqref{eq:app-trip-state} is
\begin{align}
 |\Psi_{\rm G}\rangle={}&
 \sum_{\substack{u,v\in\bits\\ \sigma\in\{+,-\}}}
 \sqrt{s\pi_{uv}q_\sigma}\,
 V_{uv}|{\rm GHZ}_\sigma\rangle
 |{\rm q},u,v,\sigma\rangle_E
 \nonumber\\
 &+
 \sum_{\lambda=0}^1
 \sqrt{\frac{1-s}{2}}\,
 |2+\lambda,4+\lambda,4+\lambda\rangle
 |{\rm c},\lambda\rangle_E .
 \label{eq:app-trip-purification}
\end{align}
All Eve labels are mutually orthogonal.  Hence
Eqs.~\eqref{eq:app-trip-state} and
\eqref{eq:app-trip-full-measurements} reproduce the complete behavior
\(P^{\rm conf}_{s,\beta,w}(abc|xyz)\), rather than only its
Parity--CHSH value and key-error rates.  The displayed realization gives
\begin{equation}
 H(A_0|E)=s\Fent(\beta),\qquad
 H(A_0|B_2)=H(A_0|C_2)=\hbin(sw/2).
 \label{eq:app-trip-terms}
\end{equation}
Consequently,
\begin{equation}
 \rDW^{\rm conf}
 \!\left(P^{\rm conf}_{s,\beta,w}\right)
 \le
 U_1(s,\beta,w)
 =
 s\Fent(\beta)-\hbin(sw/2).
 \label{eq:app-trip-upper}
\end{equation}
Thus the same one-copy upper bound \(U_1\) applies to the conference-key
construction.

It remains to show that the joint error family is preserved by partywise
parity.  Let
\[
 E_B=A\oplus B,\qquad E_C=A\oplus C
\]
denote the two relative-error bits of the complete one-copy behavior.
Their joint distribution has the symmetric form
\begin{equation}
 \begin{aligned}
 p_\eta(0,0)&=1-\frac{3\eta}{4},\\
 p_\eta(0,1)&=p_\eta(1,0)=p_\eta(1,1)=\frac{\eta}{4},
 \qquad \eta=sw .
 \end{aligned}
 \label{eq:app-trip-error-family}
\end{equation}
For \(\xi=(\xi_1,\xi_2)\in\mathbb Z_2^2\), define
\[
 \widehat p_\eta(\xi)
 =
 \sum_{u,v\in\bits}
 p_\eta(u,v)(-1)^{\xi_1u+\xi_2v}.
\]
Its Fourier coefficients are
\[
 \widehat p_\eta(0,0)=1,\qquad
 \widehat p_\eta(1,0)
 =\widehat p_\eta(0,1)
 =\widehat p_\eta(1,1)
 =1-\eta .
\]

Under partywise parity, the relative-error pairs add in
\(\mathbb Z_2^2\).  Hence \(k\) independent copies produce the convolution
power \(p_\eta^{*k}\), whose three nontrivial Fourier coefficients are
\((1-\eta)^k\).  Fourier inversion therefore returns the same symmetric
family with parameter
\begin{equation}
 \eta_k=1-(1-\eta)^k,\qquad
 Q_k=\frac{\eta_k}{2}
 =\frac{1-(1-sw)^k}{2}.
 \label{eq:app-trip-error}
\end{equation}
Thus both Alice--recipient channels remain binary symmetric with the same
error \(Q_k\).

The four correlators entering the Parity--CHSH expression take the same
one-copy values \(\ell+st\), \(\ell-st\), and \(\ell+sz\) as in the
bipartite construction.  Partywise parity raises each of them to its
\(k\)th power, so the wired Parity--CHSH value is precisely
\(\gamma_k\) in Eq.~\eqref{eq:app-gamma}.  Applying the Parity--CHSH
entropy bound to the effective tripartite behavior therefore gives
\begin{equation}
 \frac1k
 \rDW^{\rm conf}
 \!\left(
 W_k\!\left[
 \left(P^{\rm conf}_{s,\beta,w}\right)^{\otimes k}
 \right]
 \right)
 \ge
 \frac{\Fent(\gamma_k)-\hbin(Q_k)}{k}
 =
 L_k(s,\beta,w).
 \label{eq:app-trip-lower}
\end{equation}
Here \(W_k\) denotes partywise parity wiring.  The lower bound holds for
every quantum realization compatible with the wired tripartite behavior.

Equations~\eqref{eq:app-trip-upper} and
\eqref{eq:app-trip-lower} show that the tripartite construction inherits
exactly the same scalar upper and lower bounds as the bipartite one.
Therefore the fixed-\(k\) proof of Appendix~\ref{app:proof} applies
without modification, establishing the conference-key analogue of the
main-text zero-to-positive separation for every fixed \(k\ge2\).

\section{Bell locality of all bipartite marginals}
\label{app:pairwise}

We show that every bipartite marginal of the tripartite construction is
Bell local both before and after partywise parity wiring.  This rules out
an explanation of the conference-key activation in terms of an activated
Bell-nonlocal two-party link.

First consider the GHZ-diagonal privacy branch.  Tracing out any one party
from Eq.~\eqref{eq:app-ghz} removes the GHZ coherence and gives
\begin{equation}
 \frac12\left(\ketbra{00}+\ketbra{11}\right),
 \label{eq:app-reduced-ghz}
\end{equation}
independently of \(\nu\).  This state is separable and therefore generates
Bell-local correlations for arbitrary local measurements.  The error flags
act only through local output relabelings and hence preserve Bell locality,
while every bipartite marginal of the common-bit branch is manifestly
local.  By convexity of the local set, all bipartite marginals of the
complete behavior \(P^{\rm conf}_{s,\beta,w}\) are therefore Bell local.

The same property survives partywise parity wiring.  For any pair of
parties, for example Alice and Bob,
\begin{equation}
 \left[
 W_k\!\left(
 (P^{\rm conf}_{s,\beta,w})^{\otimes k}
 \right)
 \right]_{AB}
 =
 W_k\!\left[
 \left(P^{\rm conf}_{s,\beta,w}\right)_{AB}^{\otimes k}
 \right].
 \label{eq:app-marginal-wiring}
\end{equation}
Thus marginalizing Charlie after the three-party wiring is equivalent to
first taking the \(AB\) marginal and then applying the corresponding
two-party parity wiring.  Since local behaviors are closed under local
wirings, the right-hand side of Eq.~\eqref{eq:app-marginal-wiring} remains
Bell local.  The same argument applies to the \(AC\) and \(BC\) marginals.
Hence every bipartite marginal remains Bell local after partywise parity
wiring of any finite number of independent copies.

This conclusion concerns the observed bipartite marginals only.  Their Bell
locality does not, by itself, certify genuine multipartite Bell nonlocality
of the full tripartite behavior.

\section{Certified two-copy activation region}
\label{app:finite}

The asymptotic construction establishes activation for every fixed \(k\),
but approaches the local boundary with a superpolynomially small branch
weight \(s_\epsilon\).  We complement this limiting result with an explicit
two-copy witness at finite parameters and certify a nonzero neighborhood in
which the sign separation persists.

To locate such a witness, we use
\[
 m(s,\beta,w):=\min\{-U_1(s,\beta,w),L_2(s,\beta,w)\}
\]
as the objective of a numerical search within the three-parameter family.
This search gives the representative point
\begin{equation}
 s_\star=0.01148343,\qquad
 \beta_\star=1.02831117,\qquad
 w_\star=0.005111309.
 \label{eq:app-witness}
\end{equation}
Floating-point evaluation at this point gives
\begin{equation}
 U_1\simeq-3.876\times10^{-6},\qquad
 L_2\simeq+3.876\times10^{-6},
 \label{eq:app-margins}
\end{equation}
in bits per consumed elementary copy.  The numerical search is used only to
locate the witness; the sign certification below is performed with
outward-rounded interval arithmetic.

Consider the parameter box
\begin{equation}
 \begin{aligned}
 \mathcal B=\bigl\{(s,\beta,w):\;&
 s\in[0.0114830,\,0.0114846],\\
 &\beta\in[1.028302,\,1.028318],\\
 &w\in[0.0051105,\,0.0051121]\bigr\}.
 \end{aligned}
 \label{eq:app-box}
\end{equation}
Outward-rounded interval evaluation of the analytic derivatives gives,
throughout \(\mathcal B\),
\begin{align}
 \partial_sU_1&>0,&
 \partial_\beta U_1&>0,&
 \partial_wU_1&<0,\nonumber\\
 \partial_sL_2&>0,&
 \partial_\beta L_2&>0,&
 \partial_wL_2&<0.
 \label{eq:app-monotonicity}
\end{align}
Hence the largest value of \(U_1\) occurs at the corner with maximal
\(s,\beta\) and minimal \(w\), whereas the smallest value of \(L_2\)
occurs at the opposite corner.  Outward-rounded evaluation at these two
corners yields
\begin{equation}
 \sup_{\mathcal B}U_1<-3.68\times10^{-6},\qquad
 \inf_{\mathcal B}L_2>3.66\times10^{-6}.
 \label{eq:app-certificate}
\end{equation}
Therefore every point in \(\mathcal B\) satisfies
\[
 U_1<0<L_2,
\]
which establishes a rigorously certified, nonzero three-dimensional
two-copy activation region.  The interval bounds are obtained directly
from the closed analytic expressions with directed outward rounding.  The
public code~\cite{ActivationCode2026} reproduces the witness, the interval
certificate, Fig.~\ref{fig:finite-reversal}, and the block-size values
below.

The representative elementary behavior can also be wired with block sizes
other than two.  Evaluating Eqs.~\eqref{eq:app-gamma} and
\eqref{eq:app-lk} at the same fixed parameters, without reoptimization,
gives Table~\ref{tab:app-blocks}.

\begin{table}[t]
\scriptsize
\setlength{\tabcolsep}{2.4pt}
\caption{Rate bounds for the representative behavior at different block
sizes.  The \(k=1\) entry is the compatible-realization upper bound
\(U_1\); all \(k\ge2\) entries are realization-independent lower bounds
\(L_k\).  Rate bounds are given in bits per consumed elementary copy.}
\label{tab:app-blocks}
\begin{ruledtabular}
\begin{tabular}{cccc@{\qquad}cccc}
\(k\) & \(\gamma_k\) & \(Q_k\) & bound
& \(k\) & \(\gamma_k\) & \(Q_k\) & bound\\
\colrule
1 & 1.0003251 & \(2.935{\times}10^{-5}\) & \(-3.876{\times}10^{-6}\)
& 7 & 1.0019773 & \(2.054{\times}10^{-4}\) & \(+6.446{\times}10^{-6}\)\\
2 & 1.0006356 & \(5.869{\times}10^{-5}\) & \(+3.876{\times}10^{-6}\)
& 8 & 1.0022052 & \(2.347{\times}10^{-4}\) & \(+2.329{\times}10^{-6}\)\\
3 & 1.0009317 & \(8.804{\times}10^{-5}\) & \(+1.073{\times}10^{-5}\)
& 9 & 1.0024202 & \(2.641{\times}10^{-4}\) & \(-2.348{\times}10^{-6}\)\\
4 & 1.0012137 & \(1.174{\times}10^{-4}\) & \(+1.271{\times}10^{-5}\)
& 10 & 1.0026225 & \(2.934{\times}10^{-4}\) & \(-7.446{\times}10^{-6}\)\\
5 & 1.0014818 & \(1.467{\times}10^{-4}\) & \(+1.206{\times}10^{-5}\)
& 11 & 1.0028123 & \(3.227{\times}10^{-4}\) & \(-1.287{\times}10^{-5}\)\\
6 & 1.0017363 & \(1.761{\times}10^{-4}\) & \(+9.797{\times}10^{-6}\)
& 12 & 1.0029898 & \(3.521{\times}10^{-4}\) & \(-1.853{\times}10^{-5}\)\\
\end{tabular}
\end{ruledtabular}
\end{table}

For this fixed behavior, the wired lower bound is positive for
\(2\le k\le8\) and first becomes negative at \(k=9\).  Thus increasing the
block size need not improve the rate bound monotonically for a fixed
elementary behavior.  This does not affect the all-\(k\) theorem, because
that theorem allows the elementary behavior to depend on the block size:
for each fixed \(k\ge2\), an appropriate behavior is chosen before the
near-threshold limit is taken.

\end{document}